\documentclass[aps,prb,reprint,floatfix,longbibliography,superscriptaddress]{revtex4-2}
\usepackage{times}
\usepackage{amsmath}
\usepackage{amsmath,amsfonts,amssymb}
\usepackage{amsthm,mathrsfs}
\usepackage{soul,bm,array,graphicx,bbold,multirow}
\usepackage[normalem]{ulem}
\usepackage[makeroom]{cancel}
\usepackage[usenames,dvipsnames]{xcolor}
\usepackage[colorlinks=true,citecolor=blue,linkcolor=red]{hyperref}
\usepackage{pdfpages}
\usepackage{booktabs} 
\usepackage{wasysym, utfsym}
\usepackage{pifont}
\usepackage{threeparttable}
\usepackage{makecell}
\usepackage[percent]{overpic}
\usepackage{xcolor}

\newcommand{\paneltag}[1]{%
	\begingroup
	\setlength{\fboxsep}{3pt}%
	\colorbox{white}{%
		\color{black}%
		\normalfont\fontsize{8}{9}\selectfont\bfseries(#1)%
	}%
	\endgroup
}

\newcommand{\paneltagFVI}[1]{%
	\begingroup
	\setlength{\fboxsep}{3pt}%
	\colorbox{white}{%
		\makebox[16pt][l]{%
			\color{black}%
			\normalfont\fontsize{8}{9}\selectfont\bfseries(#1)%
		}%
	}%
	\endgroup
}

\makeatletter
\AtBeginDocument{\let\LS@rot\@undefined}
\makeatother
\newcolumntype{x}[1]{>{\centering\let\newline\\\arraybackslash\hspace{0pt}}p{#1}}

\DeclareMathAlphabet{\mathbbold}{U}{bbold}{m}{n}

\newcounter{subeqn} %

\makeatletter
\@addtoreset{subeqn}{equation}
\makeatother

\begin{document}
	
	\title{Stability Analysis of Coupled Topological Edge States without Symmetry Protection}

\author{Hongda Wang}
\affiliation{Center for Theoretical Physics and College of Physics,
	Jilin University, Changchun 130000, Jilin Province, China}

\author{Haijun Wang}
\email[Corresponding author: ]{hjwang@jlu.edu.cn}
\affiliation{Center for Theoretical Physics and College of Physics,
	Jilin University, Changchun 130000, Jilin Province, China}

\author{Juntao Huang}
\email[Corresponding author: ]{jthuang@imu.edu.cn}
\affiliation{School of Physical Science and Technology,
	Inner Mongolia University, Hohhot 010021, China}

\date{\today}
	
	\begin{abstract}
		{
				
				Topological phases of matter support boundary states that are robust against perturbations allowed by the protecting symmetry. Without a
				protecting symmetry, however, determining the stability of multiple edge modes
				coexisting on the same boundary requires a direct analysis of their
				allowed couplings. We investigate this problem in two representative
				systems: two Chern-insulator blocks with opposite Chern numbers
				coupled by interblock terms and the model recently proposed by Wu et al.
				[Phys. Rev. Lett. 132, 083801 (2024)] that has a vanishing
				Chern number but supports several boundary branches. Using degenerate
				perturbation theory, we project general microscopic perturbations
				onto the low-energy edge subspace and determine whether the
				projected operators can open an edge gap. For the coupled
				Chern-insulator model, gap opening requires a
				nonzero off-diagonal matrix element between the two
				counterpropagating edge modes at their crossing. In the second model, the weak translation-preserving
				perturbations considered here can shift the edge dispersions,
				split the degenerate copropagating branches, or produce both
				effects, but do not fully gap the boundary spectrum.
				A single local impurity couples to only one linear combination of
				the four degenerate boundary states, leaving the other three
				unaffected at first order because its projected perturbation has
				rank one. 
				Our results connect microscopic perturbations to the stability of
				symmetry-unprotected multichannel boundary states and provide a general
				boundary-projection framework for assessing their robustness.
		}
	\end{abstract}
	
	\maketitle

	\section{Introduction}
Topological band theory connects the topology of Bloch states to
boundary phenomena~\cite{XiaoChangNiu2010,HasanKane2010,
	QiZhang2011,Hatsugai1993,EssinGurarie2011}.
Bulk invariants and symmetry constraints provide a framework for
classifying topological insulators and semimetals and for
characterizing their boundary states~\cite{Bansil2016,Armitage2018,
	Lv2021,CanoBradlyn2021,Wieder2022,Weber2024,Bradlyn2017,Vergniory2022}.
Beyond electronic systems, topological boundary states have
been realized in photonic
systems~\cite{Leykam2026,Lu2014,Ozawa2019,KhanikaevShvets2017,
	KhanikaevAlu2024,Price2022,Ma2026ReconfigurablePhotonics,
	Dai2024ProgrammableChip},
acoustic systems~\cite{Ma2019,Xue2022,Zhu2023,ZhangWave2023},
and electrical-circuit systems~\cite{YangCircuit2024,ChenCircuit2025}.
Examples across these platforms include chiral
boundary states~\cite{Wang2009,HaldaneRaghu2008,Rechtsman2013},
valley-resolved boundary states~\cite{Dong2017,Noh2018,
	Liu2025ChiralValley,LuBilayer2018},
and boundary states in systems with high Chern
numbers~\cite{WangCircuit2023}.
These controllable platforms provide opportunities to
study boundary states and their response to perturbations.

Recent studies have explored multiple boundary channels and their
coupling~\cite{Zhao2020,Long2024,Stuhler2022,Erhardt2025,
	ZhouLuChenXie2026,Guo2026QSHSuperlattice},
but a key question remains: when several modes coexist on the same boundary, which
perturbations open an edge gap, rather than merely shift
or split the boundary branches?
Answering this question requires distinguishing the constraints imposed
by bulk topology from those imposed by protecting symmetries.
In Chern insulators~\cite{Chang2023,ZhaoKang2024,Han2024},
the bulk Chern number fixes the net chirality of the boundary
spectrum~\cite{Chiu2016,Hatsugai1993}. The Chern number alone, however, does not determine whether
a given perturbation can open a gap at the crossing of two
counterpropagating edge modes.
Protecting symmetries can further restrict intermode
coupling~\cite{KaneMele2005,Chiu2016}.
For counterpropagating modes on the same boundary 
without assuming a protecting symmetry, determining their stability therefore requires
an explicit analysis of the allowed couplings.

In this paper, we study this problem in two representative
systems: a pair of coupled Chern insulators with opposite
Chern numbers and the $C^{[2,2]}$ phase of the model introduced
in Ref.~\cite{BCSinsulator}, which supports multiple
counterpropagating boundary branches despite its vanishing
Chern number.
In the first model, counterpropagating modes cross at the same
momentum; in the second, the two modes within each valley
copropagate, while modes in opposite valleys propagate in
opposite directions.
We refer to the crossings at $k_x=0$ and $k_x=-\pi$ as the two valleys.

\begin{figure}[t]
	\centering
\begin{overpic}[width=\linewidth]{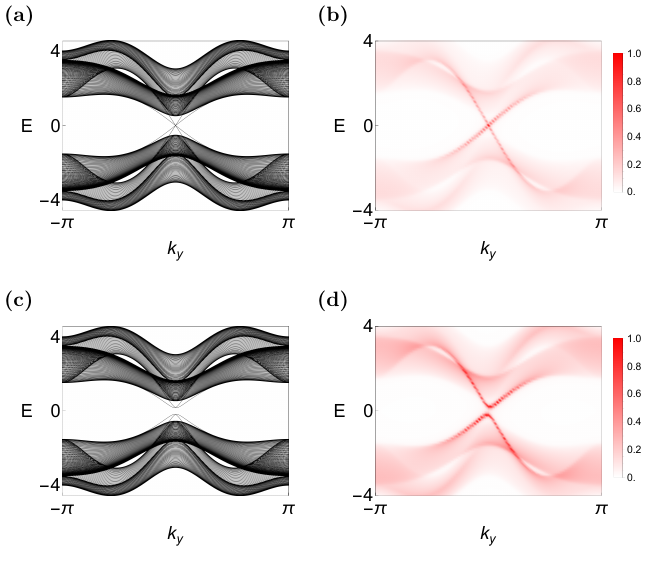}
	\put(0,81){\paneltag{a}}
	\put(47,81){\paneltag{b}}
	\put(0,38.5){\paneltag{c}}
	\put(47,38.5){\paneltag{d}}
\end{overpic}
\caption{Results for the coupled Chern-insulator model in
	Eq.~\eqref{cCI} with $M=1.5$, $c_1=3$, and 
	$c_2=1.5$.
	(a) Unperturbed band structure under open boundary conditions
	along $x$. (b) Corresponding momentum-resolved boundary
	spectral function $A_{\rm edge}(k_y,E)$, obtained by summing
	the diagonal elements of $\mathcal{A}=i(G^R-G^A)$ over both
	orbitals at the leftmost site of each Chern insulator.
	(c),(d) Same as (a),(b), respectively, with the interblock perturbation
	$0.2\,\tau_x\otimes\sigma_z$.
	The color bars in (b) and (d) show $A_{\rm edge}$ divided by
	its maximum over the sampled $(k_y,E)$ grid in each panel.
	Darker red indicates greater spectral weight on this
	normalized scale.
The strip contains 100 unit cells along $x$.
	The band structures are calculated at 201 $k_y$ points,
	while the spectral functions are evaluated on a
	$101\times81$ sampling grid in $(k_y,E)$, with
	$\eta=0.05$.}
	\label{F1}
\end{figure}

In the coupled-Chern-insulator model, two branches cross at
$k_y=0$ in the unperturbed band structure (Fig.~\ref{F1}(a)).
Both branches are visible in the left-edge spectral function
(Fig.~\ref{F1}(b)). An interblock perturbation turns this
crossing into an avoided crossing (Fig.~\ref{F1}(c)), and the
resulting gap is also visible in the left-edge spectral function
(Fig.~\ref{F1}(d)). 
This example shows that an interblock coupling can gap the crossing.
The question is then which perturbations open a gap and which leave
the crossing intact. We seek a criterion that distinguishes these
responses without relying solely on numerical diagonalization.

To this end, we use degenerate perturbation
theory~\cite{YanSongWang2018} to project microscopic
perturbations onto the low-energy boundary subspaces of
both models.
The resulting effective boundary Hamiltonians allow us to
classify perturbations according to their ability to open
an edge gap.
In the coupled-Chern-insulator model, diagonal perturbations in the edge mode basis
can shift the crossing of the two counterpropagating branches without opening a gap.
A local edge gap opens if the off-diagonal coupling is nonzero
at the momentum where the two diagonal branches cross.
For the $C^{[2,2]}$ phase of
Ref.~\cite{BCSinsulator}, we compare translation-preserving
perturbations with local impurity scattering to determine
how momentum conservation constrains intermode coupling.
Translation-preserving perturbations cannot mix states at different
crystal momenta, whereas a local impurity breaks this restriction.
Together, these results connect microscopic perturbations
with the stability of symmetry-unprotected multichannel
boundary states and may facilitate the controlled
manipulation of their boundary spectra~\cite{YangWuZhang2017}.

	\section{Coupled Chern Insulators}
	
	\subsection{Model and boundary states}We consider a two-dimensional coupled Chern-insulator model described by
	the four-band Bloch Hamiltonian~\cite{QiWuZhang2006}
	\begin{equation}
		H(\boldsymbol{k})=H_{\mathrm I}(\boldsymbol{k})\oplus H_{\mathrm{II}}(\boldsymbol{k})+H'(\boldsymbol{k}),\label{cCI}
	\end{equation}
	where
\begin{equation}
	\label{eq:shared}
	\begin{aligned}
		H_{\mathrm I}(\boldsymbol{k})={}&c_1\sin k_x\,\sigma_x+c_1\sin k_y\,\sigma_y
		+m(\boldsymbol{k})\sigma_z,\\
		H_{\mathrm{II}}(\boldsymbol{k})={}&c_2\sin k_x\,\sigma_x+c_2\sin k_y\,\sigma_y
		-m(\boldsymbol{k})\sigma_z,
	\end{aligned}
\end{equation}
with $m(\boldsymbol{k})=M-\cos k_x-\cos k_y.$
	\begin{table*}[t]
		\centering
		\scriptsize
\caption{
	Projections of $h(\boldsymbol{k})\Gamma_{ij}$ onto the
	two left-edge states of the coupled Chern-insulator model
	in the quadratic expansion about $\boldsymbol{k}=(0,0)$.
	The eight unlisted matrices $\Gamma_{ij}$ have zero
	projection at this order.
}
		\label{tab:complete_projection}
		
		\setlength{\tabcolsep}{3pt}
		\renewcommand{\arraystretch}{1.35}
		
		\begin{tabular*}{\textwidth}
			{@{\extracolsep{\fill}}c|cccccccc@{}}
			\hline
			$h(\boldsymbol{k})$
			& $\Gamma_{00}$
			& $\Gamma_{02}$
			& $\Gamma_{11}$
			& $\Gamma_{13}$
			& $\Gamma_{21}$
			& $\Gamma_{23}$
			& $\Gamma_{30}$
			& $\Gamma_{32}$ \\
			\hline
			
			$h_0$
			& $h_0\mu_0$
			& $-h_0\mu_z$
			& $\rho h_0\widetilde{\mu}_2$
			& $-\rho h_0\widetilde{\mu}_1$
			& $-\rho h_0\widetilde{\mu}_1$
			& $-\rho h_0\widetilde{\mu}_2$
			& $h_0\mu_z$
			& $-h_0\mu_0$ \\
			
			$\sin k_y$
			& $k_y\mu_0$
			& $-k_y\mu_z$
			& $\rho k_y\widetilde{\mu}_2$
			& $-\rho k_y\widetilde{\mu}_1$
			& $-\rho k_y\widetilde{\mu}_1$
			& $-\rho k_y\widetilde{\mu}_2$
			& $k_y\mu_z$
			& $-k_y\mu_0$ \\
			
			$\cos k_y$
			& $u_y\mu_0$
			& $-u_y\mu_z$
			& $\rho u_y\widetilde{\mu}_2$
			& $-\rho u_y\widetilde{\mu}_1$
			& $-\rho u_y\widetilde{\mu}_1$
			& $-\rho u_y\widetilde{\mu}_2$
			& $u_y\mu_z$
			& $-u_y\mu_0$ \\
			
			$\sin k_x$
			& $0$
			& $0$
			& $0$
			& $0$
			& $0$
			& $0$
			& $0$
			& $0$ \\
			
			$\cos k_x$
			& $u_x\mu_0$
			& $-u_x\mu_z$
			& $\rho u_x\widetilde{\mu}_2$
			& $-\rho u_x\widetilde{\mu}_1$
			& $-\rho u_x\widetilde{\mu}_1$
			& $-\rho u_x\widetilde{\mu}_2$
			& $u_x\mu_z$
			& $-u_x\mu_0$ \\
			
			\hline
		\end{tabular*}
	\end{table*}

Here \(\sigma_i\) (\(i=x,y,z\)) denote the Pauli matrices acting on the internal degrees of freedom of the block Hamiltonians \(H_{\mathrm{I}}\) and \(H_{\mathrm{II}}\).
	The nonzero real parameters $c_1$ and $c_2$ may differ
	between the two blocks.
	For $0<|M|<2$, the occupied bands of the two blocks carry
	Chern numbers of unit magnitude and opposite sign~\cite{Shen2012}. With the convention used in Appendix~\ref{app:caseI-boundary}, the Chern numbers are:
	\begin{equation}
		C_{\mathrm I}=\operatorname{sgn}M,\qquad C_{\mathrm{II}}=-\operatorname{sgn}M,
	\end{equation}
	where $\operatorname{sgn}M=+1$ for $M>0$ and $-1$ for $M<0$. Physically, the direct-sum structure describes two distinct
	Chern insulators whose corresponding boundary modes coexist
	along the same edge. The term $H'(\boldsymbol{k})$ represents
	bulk perturbations, including couplings between the two blocks.

\begin{figure}[t]
	\centering
	\begin{overpic}[width=\linewidth]{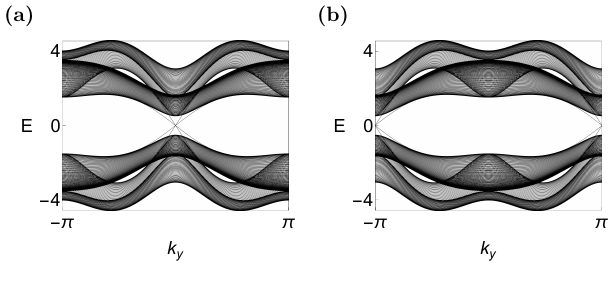}
		\put(0,42.1){\paneltag{a}}
		\put(51.5,42.1){\paneltag{b}}
	\end{overpic}
	\caption{Band structures of the unperturbed coupled Chern-insulator
		model with (a) $M=1.5$ and (b) $M=-1.5$.
		All other model parameters and numerical settings are the
		same as in Fig.~\ref{F1}. The edge crossing occurs at
		$k_y=0$ for $M>0$ and at the Brillouin-zone boundary
		for $M<0$.}
	\label{F2}
\end{figure}

	We note that the magnitude of a nonzero $c_i$ does not affect
	these Chern numbers, because $c_i$ can be varied continuously
	without closing the bulk gap. We take $c_1,c_2>0$.
	For $c_1=c_2$, the antiunitary operator
	$\Theta=(\tau_x\otimes i\sigma_y)\mathcal K$ satisfies
	$\Theta^2=-1$ and $\Theta H(\boldsymbol{k})\Theta^{-1}=H(-\boldsymbol{k})$ when $H'(\boldsymbol{k})=0$,
	so the two blocks realize the quantum spin Hall limit~\cite{KaneMele2005}.
	Here we instead take $c_1\neq c_2$, and this time-reversal symmetry is absent.
	We impose open boundary conditions (OBC) along the $x$ direction and retain translation
	invariance along $y$. The two edge branches cross at $k_y=0$
	for $0<M<2$ and at 
	$k_{y}=\pi$ for $-2<M<0$,
	as illustrated in Figs.~\ref{F2}(a) and \ref{F2}(b), respectively. For the analytical projection below, we take $0<M<2$. Expanding the unperturbed part of the lattice
	Hamiltonian in 
	Eq.~\eqref{cCI} about $\boldsymbol{k}=(0,0)$
	to quadratic order in momentum~\cite{Shen2012}, replacing
	$k_x$ by $-i\partial_x$, and solving the resulting eigenvalue
	equation, we obtain the normalized left-edge states
	\begin{equation}
		\psi_a(x,y)=f_a(x)e^{ik_y y}\chi_a,
		\qquad a=1,2. \label{LESs}
	\end{equation}
	Here $a=1,2$ labels the two left-edge states, whose transverse
	profiles are
	$f_a(x)=\mathcal N_a
	(e^{-\lambda_a^+x}-e^{-\lambda_a^-x})$,
	with decay roots
	$\lambda_a^\pm=c_a\pm\sqrt{c_a^2+K}$ and
	$K=2(M-2)+k_y^2$.
	The internal spinors are
	$\chi_1=(-1,i,0,0)^{\mathsf T}/\sqrt{2}$ and
	$\chi_2=(0,0,1,i)^{\mathsf T}/\sqrt{2}$,
	and the normalization factors are
	$\mathcal N_a=\sqrt{|c_aK|/|c_a^2+K|}$ for
	$\mathcal D_a\neq0$.
	Because $\chi_1$ and $\chi_2$ belong to different blocks,
	the two edge states are orthogonal and require no additional
	orthogonalization.
	The corresponding dispersions are
	\begin{equation}
		E_1(k_y)=-c_1k_y,\qquad E_2(k_y)=c_2k_y.
		\label{eq:caseI-dispersions}
	\end{equation}
	Normalizability requires $K<0$. We define
	$\mathcal D_a(k_y)=c_a^2+K$ to classify the decay roots:
	positive, negative, and zero values correspond to distinct
	real roots, complex-conjugate roots, and coincident roots,
	respectively.
	The derivation and the classification of the decay roots
	are given in Appendix~\ref{app:caseI-boundary}. In the parameter regimes considered below,
	$\mathcal D_a(k_y)\neq0$ for $a=1,2$ over the momentum range relevant
	to the edge-state projection. The following calculations
	therefore concern only noncoincident decay roots.

	\subsection{Perturbation analysis}
We now examine how bulk perturbations act within the
edge-state subspace constructed above.
Let $\tau_i$ and $\sigma_j$ act in the block and orbital
spaces, respectively, and define
$\Gamma_{ij}=\tau_i\otimes\sigma_j$.
Here $i,j\in\{0,1,2,3\}$ label the matrix components:
$\tau_0=\sigma_0=I_2$, while $1,2,3$ correspond to the
$x,y,z$ Pauli components.
For each fixed pair $(i,j)$, a basis perturbation is written as
\begin{equation}
	H'(\boldsymbol{k})=\delta\,h(\boldsymbol{k})\Gamma_{ij}.
\end{equation}
For the translation-preserving bulk perturbations considered
below, we restrict the momentum dependence to the basis
functions $1$, $\sin k_x$, $\cos k_x$, $\sin k_y$, and $\cos k_y$.
The constant function represents
on-site terms, while the sine and
cosine functions describe nearest-neighbor hopping along $x$ or $y$.
We analyze each product $h(\boldsymbol{k})\Gamma_{ij}$ separately
as a minimal perturbation; any translation-preserving perturbation
up to nearest-neighbor range can be expressed as a linear
combination of these products.
At fixed $k_y$, we project the bulk perturbation $H'$ onto the
subspace spanned by the two left-edge states
$\{|\psi_1(k_y)\rangle,|\psi_2(k_y)\rangle\}$ given in Eq.~(\ref{LESs}).
In this basis, the matrix elements factorize as
\begin{equation}
	V_{ab}^{ij}(k_y)
	= \langle\psi_a(k_y)|H'|\psi_b(k_y)\rangle
	= \delta\,I_{ab}[h]\,T_{ab}^{ij},
\end{equation}
where $a,b\in\{1,2\}$ label the edge states.
The spatial integral
$I_{ab}[h]=\int_0^\infty f_a^*(x)\,h(-i\partial_x,k_y)\,f_b(x)\,dx$
is the matrix element of $h$ between the functions $f_a(x)$ and $f_b(x)$. The internal factor
$T_{ab}^{ij}=\chi_a^\dagger\Gamma_{ij}\chi_b$
is the matrix element of $\Gamma_{ij}$ between the internal
spinors $\chi_a$ and $\chi_b$. Thus, a given perturbation term
couples the two edge modes at first order only if both
$I_{12}[h]$ and $T_{12}^{ij}$ are nonzero.
For the chosen perturbation $h(\boldsymbol{k})\Gamma_{ij}$,
the elements $V_{ab}^{ij}(k_y)$ form the $2\times2$ matrix
$V^{ij}(k_y)$ in the edge basis. Adding this matrix to the
unperturbed edge Hamiltonian gives, 
\begin{equation}
	\begin{aligned}
		H_{\mathrm{edge}}(k_y)
		&= \operatorname{diag}\!\bigl(E_1(k_y),E_2(k_y)\bigr)
		+ V^{ij}(k_y) \\
		&= d_0(k_y)\mu_0
		+ \sum_{\alpha=x,y,z} d_\alpha(k_y)\mu_\alpha,
	\end{aligned}
	\label{eq:projected-edge-general}
\end{equation}
where $\mu_0$ is the identity matrix and $\mu_{x,y,z}$ are the Pauli
matrices in the edge basis; $d_{0}(k_{y})$ and $d_{\alpha}(k_{y})$ are the corresponding expansion coefficients. In the absence of off-diagonal
coupling, the two edge dispersions are $d_0(k_y)\pm d_z(k_y)$.
They cross at the momentum $k_y^*$ defined through $d_z(k_y^*)=0$,
with crossing energy $E_*=d_0(k_y^*)$.

We then add a weak off-diagonal coupling that is nonzero at
$k_y^*$, i.e., one that satisfies
\begin{equation}
	d_x^2(k_y^*)+d_y^2(k_y^*)>0.
	\label{eq:mass-criterion}
\end{equation}
This coupling opens a local edge gap between the counterpropagating
branches. Appendix~\ref{app:two-branch} derives this result and
distinguishes it from degeneracy lifting between copropagating
branches. Thus, the diagonal part of $H_{\mathrm{edge}}$ determines
where the perturbed diagonal branches cross,
while the off-diagonal matrix element at $k_y^*$ determines
whether a local edge gap opens.

Table~\ref{tab:complete_projection} summarizes the form of
perturbations after projection, as derived in Appendix~\ref{app:caseI-projection}.
Here $h_0$ denotes 
an arbitrary constant, and we use
$u_y=1-k_y^2/2$ and $u_x=1+K/2$ for the factors in the
$\cos k_y$ and $\cos k_x$ rows, respectively.

For the off-diagonal entries, we write the overlap of the two
edge-state envelopes as $\langle f_1|f_2\rangle=\rho\nu_{12}$,
where $\rho=2\sqrt{c_1c_2}/(c_1+c_2)$ is its magnitude and
$\nu_{12}$ its phase factor. The matrices appearing in these
entries are
\[
\widetilde{\mu}_1=
\begin{pmatrix}0&\nu_{12}\\ \nu_{12}^*&0\end{pmatrix},
\qquad
\widetilde{\mu}_2=
\begin{pmatrix}0&-i\nu_{12}\\ i\nu_{12}^*&0\end{pmatrix}.
\]
Table~\ref{tab:sector_matrices} lists their explicit forms in
each decay-root sector for the phase convention used in
Appendix~\ref{app:caseI-projection}.
	
	Eq.~\eqref{eq:mass-criterion} makes the distinction transparent:
	the diagonal channels $\Gamma_{00}$, $\Gamma_{02}$, $\Gamma_{30}$,
	and $\Gamma_{32}$ can modify the diagonal dispersions and shift the crossing, whereas the off-diagonal
	channels $\Gamma_{11}$, $\Gamma_{13}$, $\Gamma_{21}$, and
	$\Gamma_{23}$ can generate a transverse mass.
	The other eight tensor-product matrices have zero projection.

	The plus sign in
	$\cos k_x\mapsto1+\partial_x^2/2$
	follows from $k_x\mapsto-i\partial_x$. Consequently,
	this sign is fixed by the substitution and is not a gauge choice.
	\begin{equation}
		I_{12}[\cos k_x]
		=\left(1+\frac{K}{2}\right)\rho\nu_{12}.
	\end{equation}
	Thus, the off-diagonal spatial integral for $\cos k_x$ differs
	from that for the constant perturbation only by the real factor
	$1+K/2$. At the unperturbed
	crossing, $K=2(M-2)$, and hence
	\begin{equation}
		I_{12}[\cos k_x]\big|_{k_y=0}
		=(M-1)\rho\nu_{12}.
	\end{equation}

Within the first-order projected Hamiltonian, the results
can be summarized as follows:
	\begin{itemize}
		\item The projection of $\sin k_x$ vanishes within the
		quadratic continuum expansion about $k_x=k_y=0$. The
		$\sin k_y$ factor vanishes at the unperturbed crossing
		$k_y=0$, but can generate a nonzero transverse coupling if
		additional diagonal perturbations shift the crossing to $k_y^*\neq0$.
		
		\item A constant factor and $\cos k_y$ remain nonzero in a
		neighborhood of $k_y=0$. When their internal matrix projects
		onto an off-diagonal edge operator, they can open an avoided
		crossing, provided that the total transverse coupling at the
		actual crossing does not vanish.
		
		\item For the $\cos k_x$ factor, the off-diagonal spatial
		overlap is proportional to $2(M-1)+k_y^2$. When the internal
		matrix projects onto an off-diagonal edge operator, this
		perturbation opens an avoided crossing for
		$M\neq1$. At $M=1$, the overlap vanishes at $k_y=0$, but
		becomes nonzero if additional diagonal perturbations shift the crossing
		to $k_y^*\neq0$. Within the first-order projected Hamiltonian, the
		off-diagonal coupling at the shifted crossing is
		proportional to $\delta\,(k_y^*)^2$ for $M=1$.
	\end{itemize}

\begin{figure}[t]
	\centering
	\begin{overpic}[width=\linewidth]{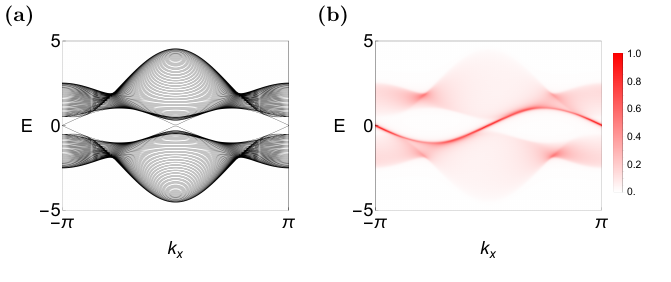}
		\put(0,39.4){\paneltag{a}}
		\put(47,39.4){\paneltag{b}}
	\end{overpic}
	\caption{(a) Band structure of the Zero-Chern-Number model
		in the unperturbed $C^{[2,2]}$ phase with open boundary
		conditions along $y$.
		(b) Momentum-resolved local density of states (LDOS),
		summed over the two orbitals in the outermost unit cell
		at the upper edge.
			The LDOS is calculated as
			$\rho_{\mathrm{edge}}(k_x,E)
			=-\frac{1}{\pi}\operatorname{Im}
			\sum_{\alpha=A,B}G^R_{N_y\alpha,N_y\alpha}(k_x,E)$,
			where
			$G^R(k_x,E)=[(E+i\eta)I-H_{\mathrm{OBC}}(k_x)]^{-1}$
			and $H_{\mathrm{OBC}}(k_x)$ is the Hamiltonian with
			open boundary conditions along $y$.
		The dark in-gap features correspond
		to the two pairs of upper-edge states.
		In all LDOS panels of Figs.~\ref{F4}--\ref{F6},
		the color scale runs from 0 to 1: the LDOS in each panel
		is divided by its maximum over the sampled $(k_x,E)$ grid.
		Darker red indicates a larger normalized LDOS.
		The system contains 80 unit cells along $y$; the band
		structure uses 100 momenta, and the LDOS is evaluated on a
		$200\times200$ $(k_x,E)$ grid with $\eta=0.05$.}
	\label{F4}
\end{figure}

\section{Zero-Chern-number model with multiple edge modes}
	
		\subsection{Model and boundary states}
	We next consider the two-band lattice model introduced in
	Ref.~\cite{BCSinsulator}. Its band topology is characterized by
	the numbers $m$ and $n$ of positive and negative Berry-connection
	singularities (BCSs), which predict the numbers of clockwise and
	counterclockwise chiral edge states, respectively. In the notation
	of Ref.~\cite{BCSinsulator}, the Chern numbers of the upper and
	lower bands are
	\begin{equation}
		C_{+}^{[m,n]}=m-n,\qquad
		C_{-}^{[n,m]}=n-m,
	\end{equation}
	respectively. Following Ref.~\cite{BCSinsulator}, we use the
	upper-band Chern number to label the topological phase and omit
	the band index. 
	Here $m$ and $n$ count the BCSs of the upper band,
	i.e., the zeros of $(h_x,h_y)$ with $h_z<0$; the lower-band
	BCSs have $h_z>0$. Phases with both $m$ and $n$ nonzero can therefore
	support coexisting edge states of opposite chiralities. In
	particular, when $m=n\neq0$, the Chern number vanishes although
	both types of chiral edge states remain present.
	Edge states at zero Chern number also occur through other mechanisms in static~\cite{LiuWakabayashi2017,WuJinSong2020}
	and driven~\cite{Kitagawa2010,Rudner2013,WangChenZhang2018,RudnerLindner2020} systems.
	The Bloch Hamiltonian of Ref.~\cite{BCSinsulator} is
	\begin{equation}
		H(\boldsymbol{k})=h_x(\boldsymbol{k})\sigma_x+h_y(\boldsymbol{k})\sigma_y+h_z(\boldsymbol{k})\sigma_z,
	\end{equation}
	with
\begin{equation}
	\label{eq:h_shared}
	\begin{aligned}
		h_x(\boldsymbol{k})={}&J+(J+\lambda\cos k_x)\cos k_y+\kappa\cos k_x\cos2k_y,\\
		h_y(\boldsymbol{k})={}&(J+\lambda\cos k_x)\sin k_y+\kappa\cos k_x\sin2k_y,\\
		h_z(\boldsymbol{k})={}&-J\sin k_x.
	\end{aligned}
\end{equation}
	
	We set $J=\lambda=1$ and $\kappa=1.5$, for which the model is in
	the $C^{[2,2]}$ phase, with 
	two positive and two negative BCSs of the upper band
	and a vanishing Chern number.
	We impose OBC along $y$ and label the unit cells by
	$j_y=1,\ldots,N_y$, counting inward from the upper edge. The band structure in Fig.~\ref{F4}(a) shows in-gap branches
	crossing zero energy at $k_x=0$ and 
	$k_{x}=\pi$;
	their weight on the upper edge is visible in the LDOS in
	Fig.~\ref{F4}(b).
	At fixed $k_x$, the upper-edge state has support only on the
	$B$ sublattice~\cite{BCSinsulator}. In the $(A,B)$ basis,
	its wave function is proportional to
	$\rho(k_x)^{j_y-1}(0,1)^{\mathsf T}$, where $\rho(k_x)$ is the
	decay factor per unit cell along the open $y$ direction.
	The edge-localized solutions satisfy $|\rho(k_x)|<1$, with
	$\rho(k_x)$ determined by
	\begin{equation}
		\kappa\cos k_x\,\rho^2+(J+\lambda\cos k_x)\rho+J=0.
		\label{eq:rho-polynomial}
	\end{equation}
	The two-state upper-edge projection used below applies near the two crossings, where both decay roots satisfy $|\rho|<1$.
	We denote the normalizable roots by $\rho_a(k_x)$ and set $k_{1,2}^{*}=0$ and $k_{3,4}^{*}=-\pi$. Below, we use an overbar to denote the value of a quantity at the corresponding crossing
	momentum $k_a^*$, i.e., $\bar{O}\equiv O(k^{*}_{a})$. For these parameters, the decay factors at
	the crossings are
	\begin{equation}
		\begin{aligned}
		\bar\rho_{1,2}\equiv\rho_{1,2}(0)
		&=\frac{-2\pm i\sqrt2}{3},\\
		\bar\rho_{3,4}\equiv\rho_{3,4}(-\pi)
		&=\pm\sqrt{\frac23}.
		\end{aligned}
		\label{eq:rho-exact}
	\end{equation}
	Thus $\bar\rho_1$ and $\bar\rho_2$ are a complex-conjugate pair, whereas $\bar\rho_3$ and $\bar\rho_4$ are distinct real roots. All four roots satisfy $|\bar{\rho}_a|=\sqrt{2/3}$. In the thermodynamic limit, the exact normalized lattice states are
	\begin{equation}
		|\psi_a(k_x)\rangle
		=\mathcal{N}_a(k_x)\sum_{j_y=1}^{N_y}
		\rho_a(k_x)^{j_y-1}c_{j_y,k_x}^\dagger|0\rangle
		\otimes(0,1)^{\mathrm T}.
		\label{eq:caseII-lattice-state}
	\end{equation}
	
	Here $N_y$ is the number of unit cells along the open $y$
	direction. In the limit $N_y\to\infty$, the normalization
	factor is $\mathcal{N}_a(k_x)=\sqrt{1-|\rho_a(k_x)|^2}$.
	At the crossing momenta, it therefore takes the same value
	$\overline{\mathcal{N}}_a
	=\mathcal{N}_a(k_a^*)=1/\sqrt{3}$ for all four states. The two root solutions at the same $k_x$ are not orthogonal. Defining $S_{ab}(k_x)=\langle\psi_a(k_x)|\psi_b(k_x)\rangle$ and $g_{ab}(k_x)=\sqrt{1-|S_{ab}(k_x)|^2}$, we use
	\begin{equation}
		\begin{aligned}
			|\varphi_a(k_x)\rangle
			&=|\psi_a(k_x)\rangle,\\
			|\varphi_b(k_x)\rangle
			&=\frac{1}{g_{ab}(k_x)}
			\Bigl[
			|\psi_b(k_x)\rangle
			-S_{ab}(k_x)|\psi_a(k_x)\rangle
			\Bigr],
		\end{aligned}
		\label{eq:caseII-GS-main}
	\end{equation}
	for the pairs $(a,b)=(1,2)$ and $(3,4)$. At the crossing points,
$
		\bar S_{12}=\frac{7+4i\sqrt2}{27},
		$ and $\bar S_{34}=\frac15,$
	so the Gram--Schmidt denominators are finite.

		\begin{figure}[t]
			\centering
			\begin{overpic}[width=\linewidth]{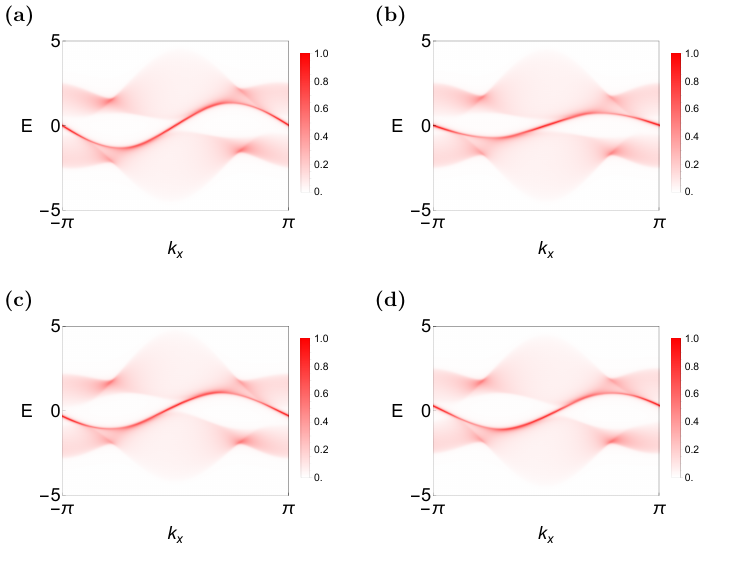}
				\put(0,75.6){\paneltag{a}}
				\put(51.2,75.6){\paneltag{b}}
				\put(0,36.5){\paneltag{c}}
				\put(51.2,36.5){\paneltag{d}}
			\end{overpic}
			\caption{LDOS of boundary states under $k_x$-dependent perturbations $0.3\sin k_x\,\sigma_0$ (a), $0.3\sin k_x\,\sigma_z$ (b), $0.3\cos k_x\,\sigma_0$ (c), and $0.3\cos k_x\,\sigma_z$ (d). The $\sigma_0$ and $\sigma_z$ terms enter with opposite signs because the boundary spinor is a $\sigma_z=-1$ eigenstate. 
			The lattice size, LDOS grid, and broadening are the same as in Fig.~\ref{F4}.}
			\label{F5}
		\end{figure}

	For each degenerate pair, we define the relative momentum
	$q_x=k_x-k_a^{*}$, where
	$k_{1,2}^{*}=0$ and $k_{3,4}^{*}=-\pi$. Thus,
	$q_x=k_x$ for $a=1,2$, whereas $q_x=k_x+\pi$ for $a=3,4$.
	We use the same symbol $q_x$ for the local momentum measured
	from the two respective crossing points. After orthonormalizing the two states within each degenerate
	pair, we obtain the unperturbed edge Hamiltonian
	\begin{equation}
		H_{\mathrm{edge}}^{(0)}(q_x)
		= \sin q_x\,\operatorname{diag}(1,1,-1,-1).
	\end{equation}
	Because Eq.~\eqref{eq:rho-polynomial} depends on $k_x$ through
	$\cos k_x$, the decay factors satisfy
	\begin{equation}
		\rho_a(k_a^{*}+q_x)=\bar\rho_a+O(q_x^2).
	\end{equation}
	Nevertheless, the translation-preserving projections below retain
	the full $k_x$ dependence of $\rho_a(k_x)$, $\mathcal N_a(k_x)$, and
	$S_{ab}(k_x)$. The normalization and overlaps are
	detailed in Appendix~\ref{app:caseII-basis}.

		\begin{figure*}[t]
			\centering
			\begin{overpic}[width=\textwidth]{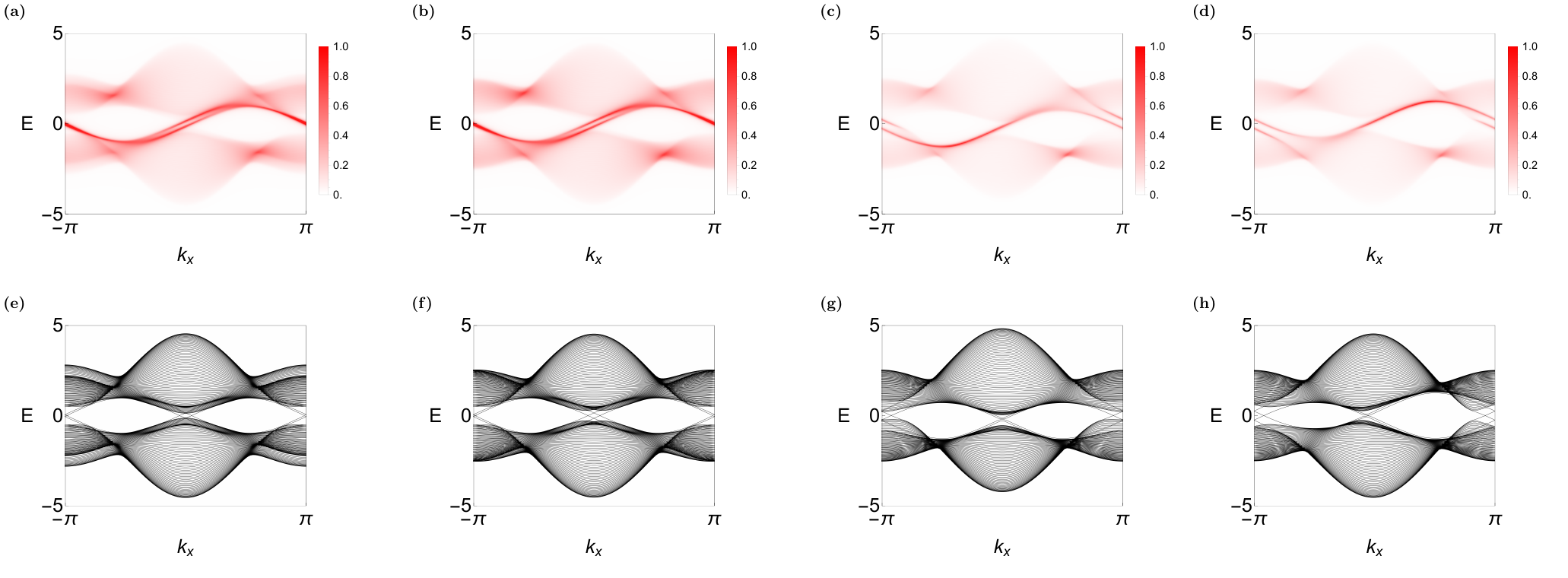}
				\put(0,36.3){\paneltag{a}}
				\put(26,36.3){\paneltag{b}}
				\put(52,36.3){\paneltag{c}}
				\put(75.8,36.3){\paneltag{d}}
				
				\put(0,17.7){\paneltag{e}}
				\put(26,17.7){\paneltag{f}}
				\put(52,17.7){\paneltag{g}}
				\put(75.8,17.7){\paneltag{h}}
			\end{overpic}
			\caption{Normalized LDOS (upper row) and band structures (lower row) under $0.3\sin k_y\,\sigma_0$ (a,e), $0.3\sin k_y\,\sigma_z$ (b,f), $0.3\cos k_y\,\sigma_0$ (c,g), and $0.3\cos k_y\,\sigma_z$ (d,h). The perturbations lift the degeneracy within each pair.
				For the cosine perturbations, panels (c,d) show different
				boundary-LDOS intensities for the split branches. 
				The lattice size, momentum grids, and LDOS broadening
				are the same as in Fig.~\ref{F4}. }
			\label{F6}
		\end{figure*}

	\subsection{Translation-preserving perturbations}

	All four boundary spinors are proportional to
	$(0,1)^{\mathsf T}$. Therefore, only perturbations proportional
	to $\sigma_0$ or $\sigma_z$ have a nonzero first-order projection.
	We denote their orbital expectation value by
	\begin{equation}
		\zeta=+1\quad(\sigma_0),\qquad \zeta=-1\quad(\sigma_z).
	\end{equation}

	For perturbations that depend only on $k_x$, momentum remains conserved and states near $k_x=0$ cannot mix with states near $k_x=-\pi$. The effective Hamiltonians are
\begin{equation}
	\label{eq:caseII-kx-results}
	\begin{aligned}
		H_{\mathrm{edge}}[\delta h_0\sigma_{0,z}]&=\sin q_xD+\zeta\delta h_0\,\mathbb{I}_4,\\
		H_{\mathrm{edge}}[\delta\sin k_x\sigma_{0,z}]&=(1+\zeta\delta)\sin q_xD,\\
		H_{\mathrm{edge}}[\delta\cos k_x\sigma_{0,z}]&=(\sin q_x+\zeta\delta\cos q_x)D,
	\end{aligned}
\end{equation}
	where $D=\operatorname{diag}(1,1,-1,-1)$. 
	For a given orbital structure, the constant term shifts
	all four branches by the same amount. The $\sin k_x$ perturbations
	change the slope of the edge dispersion and hence
	renormalize the edge-state effective velocity near the crossing (Fig.~\ref{F5}(a,b)),
	whereas the $\cos k_x$ perturbations shift their zero-energy
	crossings in momentum (Fig.~\ref{F5}(c,d)). In both cases,
	the two branches within each pair remain degenerate.

	The factors $\sin k_y$ and $\cos k_y$ become nearest-neighbor hopping operators under OBC and can mix the two decay solutions belonging to the same zero-energy momentum. Translation symmetry along $x$ still forces the $4\times4$ projected Hamiltonian to remain block diagonal,
	\begin{equation}
		H_{\mathrm{edge}}(q_x)=
		\begin{pmatrix}
			\sin q_x\,\mathbb I_2+M_1(q_x)&0\\
			0&-\sin q_x\,\mathbb I_2+M_2(q_x)
		\end{pmatrix}.
		\label{eq:caseII-block-form}
	\end{equation}
Here $M_1(q_x)$ and $M_2(q_x)$ are the perturbation matrices
projected onto the edge-state pairs $(1,2)$ and $(3,4)$,
respectively. These matrices generally lift the degeneracy
within each pair. For the $\sin k_y$ perturbations, the splitting
is visible in both the band structure (Fig.~\ref{F6}(e,f)) and
the boundary LDOS (Fig.~\ref{F6}(a,b)). For the $\cos k_y$
perturbations, both split branches are visible in the band
structure (Fig.~\ref{F6}(g,h)), but one is less distinct in
the LDOS at the outermost unit cell over part of the Brillouin
zone (Fig.~\ref{F6}(c,d)). In both cases, the two branches
within each pair propagate in the same direction, so lifting
their degeneracy does not open a local edge gap.

	For either pair $(a,b)$ at the conserved momentum $k_x$,
	we use the shorthand
	\begin{equation}
		\rho_j\equiv\rho_j(k_x),\qquad
		s_{ab}\equiv\frac{S_{ab}(k_x)}{g_{ab}(k_x)},
	\end{equation}
	where $j=a,b$. The perturbations
	$\delta\sin k_y\,\sigma_{0,z}$ and
	$\delta\cos k_y\,\sigma_{0,z}$ give
	\begin{equation}
		M_{(a,b)}^{(\sin)}(k_x)=\frac{-i\zeta\delta}{2}
		\begin{pmatrix}
			\rho_a^*-\rho_a
			&
			s_{ab}(\rho_a-\rho_b)
			\\
			s_{ab}^*(\rho_b^*-\rho_a^*)
			&
			\rho_b^*-\rho_b
		\end{pmatrix},
		\label{eq:Msin-main}
	\end{equation}
	and
	\begin{equation}
		M_{(a,b)}^{(\cos)}(k_x)=\frac{\zeta\delta}{2}
		\begin{pmatrix}
			\rho_a^*+\rho_a
			&
			s_{ab}(\rho_b-\rho_a)
			\\
			s_{ab}^*(\rho_b^*-\rho_a^*)
			&
			\rho_b^*+\rho_b
		\end{pmatrix}.
		\label{eq:Mcos-main}
	\end{equation}
	The blocks in 
	Eq.~\eqref{eq:caseII-block-form} are
	$M_1(q_x)=M_{(1,2)}^{(\nu)}(q_x)$ and
	$M_2(q_x)=M_{(3,4)}^{(\nu)}(-\pi+q_x)$,
	where $\nu=\sin,\cos$ denotes the corresponding perturbation. Their values at the unperturbed
	crossings follow by setting $k_x=0$ for the pair $(1,2)$
	and $k_x=-\pi$ for the pair $(3,4)$.
	The derivation of these projected matrices is given in
	Appendix~\ref{app:caseII-projection}.

\begin{figure*}[t]
	\centering
\begin{overpic}[width=\textwidth]{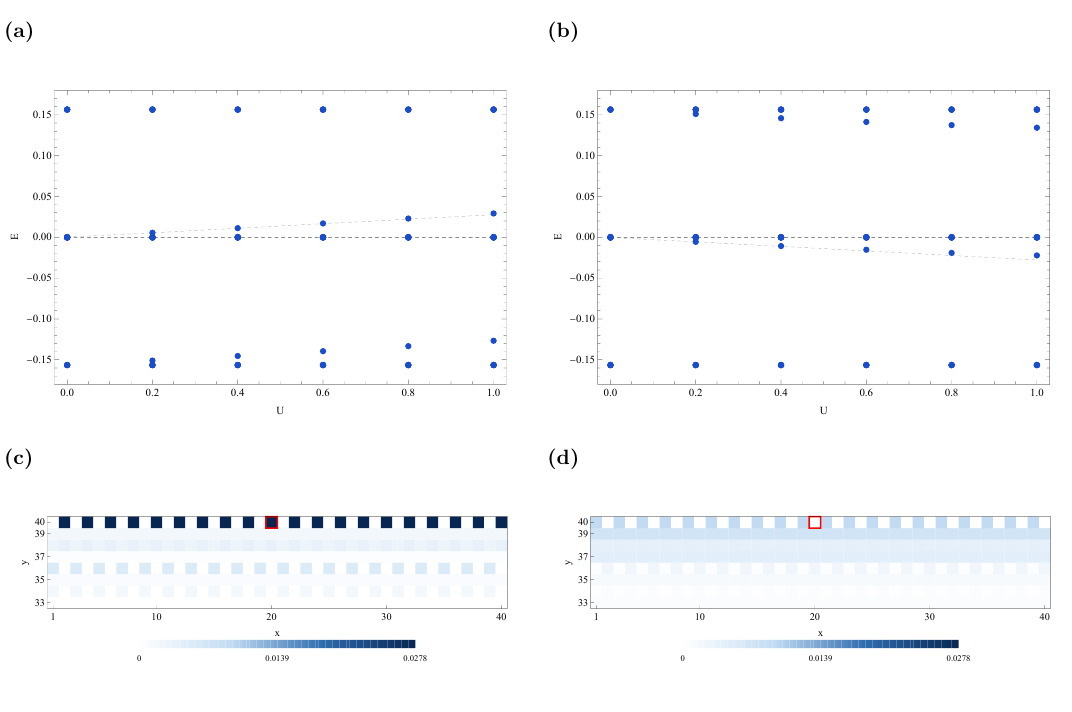}
	\put(0,62.9){\paneltagFVI{a}}
	\put(50.7,62.9){\paneltagFVI{b}}
	\put(0,23.1){\paneltagFVI{c}}
	\put(50.7,23.1){\paneltagFVI{d}}
\end{overpic}
\caption{Single-impurity response of a $40\times40$ lattice
	with $J=\lambda=1$ and $\kappa=1.5$, periodic along $x$ and
	open along $y$. The impurity is at $(x_0,y_0)=(20,40)$, corresponding
	to the inward-counting coordinate $j_0=1$. (a),(b) Low-energy
	spectra for local $U\sigma_0$ and $U\sigma_z$ impurities. Blue
	dots are eigenvalues of the full finite lattice, and gray dashed lines show the corresponding fixed eight-state projected spectrum.
	(c),(d) Probability density of the projected bright combination
	and mean density of the three projected dark combinations.
	Both maps sum over the two orbitals and use the same color scale;
	only $y=33,\ldots,40$ is shown. Red outlines mark the impurity site.}
\label{fig:impurity-response}
\end{figure*}
	
\subsection{Local impurity scattering}

	To probe the stability of the boundary states against a local impurity, we consider a static local impurity at $i_0=(x_0,y_0)$
	with orbital structure $\sigma_0$ or $\sigma_z$.
	To distinguish the orbital spinor from its individual
	components, we write
	\begin{equation}
		\boldsymbol{c}_{i}
		=
		\begin{pmatrix}
			c_{i,A}\\
			c_{i,B}
		\end{pmatrix},
		\qquad
		\boldsymbol{c}_{k_x,y}
		=
		\begin{pmatrix}
			c_{k_x,y,A}\\
			c_{k_x,y,B}
		\end{pmatrix}.
	\end{equation}
	The local impurity Hamiltonian is~\cite{BiswasBalatsky2010,BlackSchafferBalatsky2012,Slager2015}
\begin{equation}
	H_{\mathrm{imp}}^{(j)}
	=U\boldsymbol{c}_{i_0}^{\dagger}\sigma_j\boldsymbol{c}_{i_0}
	=\frac{U}{N_x}\sum_{k_x,k_x'}
	e^{-i(k_x-k_x')x_0}
	\boldsymbol{c}_{k_x,y_0}^{\dagger}
	\sigma_j\boldsymbol{c}_{k_x',y_0},
	\label{28}
\end{equation}
	where $j=0,z$. The $\sigma_0$ term is a scalar impurity, whereas
	the $\sigma_z$ term gives opposite on-site potentials
	on the two orbitals. Both break translation symmetry
	along $x$.

The impurity can therefore couple boundary states in the
two valleys. Since these modes propagate in opposite
directions, nonzero intervalley matrix elements allow
backscattering. Because the impurity is static, the scattering is elastic and energy is conserved,
so we consider four unperturbed edge states at the same
energy $E_0$, with momenta chosen as
\begin{equation}
	\begin{aligned}
		k_1=k_2&=-\delta k,\\
		k_3=k_4&=-\pi+\delta k.
	\end{aligned}
\end{equation}
Thus, measured from the respective zero-energy
crossings at $0$ and $-\pi$, the relative momenta
are $-\delta k$ for the first pair and $+\delta k$
for the second pair.
Since the unperturbed edge dispersion is
$E(k_x)=J\sin k_x$, all four states have the same energy
\begin{equation}
	E_0=-J\sin\delta k.
\end{equation}
Here $E_0$ denotes the energy before the impurity is
introduced, and $\delta k$ is a small signed momentum
deviation. At $\delta k=0$, the four states lie at
the unperturbed zero-energy crossings.
For brevity, write
$|\varphi_a\rangle=|\varphi_a(k_a)\rangle$.

	All four boundary states are supported on the $B$
	orbital. Using the same notation as above,
	their orbital matrix element is
	\begin{equation}
		\zeta=
		\begin{pmatrix}0&1\end{pmatrix}
		\sigma_j
		\begin{pmatrix}0\\1\end{pmatrix}
		=
		\begin{cases}
			+1,&j=0,\\
			-1,&j=z.
		\end{cases}
	\end{equation}
	The projected impurity matrix elements are therefore
	\begin{equation}
		\begin{aligned}
			\langle\varphi_a|
			H_{\mathrm{imp}}^{(j)}
			|\varphi_b\rangle
			&=
			\zeta U\langle\varphi_a|
			c_{i_0,B}^{\dagger}c_{i_0,B}
			|\varphi_b\rangle\\
			&=
			\frac{\zeta U}{N_x}
			A_a^*(E_0)A_b(E_0).
		\end{aligned}
	\end{equation}

The amplitudes $A_a(E_0)$ follow directly from the
orthonormal boundary states in
Appendix~\ref{app:caseII-basis}. The impurity's layer index counted inward from the upper
edge is $j_0=N_y+1-y_0$.
For $(a,b)=(1,2)$ or $(3,4)$, this gives
\begin{equation}
	\begin{aligned}
		A_a(E_0)
		&=e^{ik_a x_0}\mathcal N_a\rho_a^{j_0-1},\\
		A_b(E_0)
		&=\frac{e^{ik_a x_0}}{g_{ab}}
		\left(
		\mathcal N_b\rho_b^{j_0-1}
		-S_{ab}\mathcal N_a\rho_a^{j_0-1}
		\right).
	\end{aligned}
\end{equation}
Here $k_a=k_b$ within each pair, and all transverse
profile parameters on the right-hand side are
evaluated at that pair's crystal momentum.
	The product $A_a^*A_b$ retains the position-dependent
	phase $e^{i(k_b-k_a)x_0}$, including for intervalley
	matrix elements.
For the boundary impurity considered here, $j_0=1$.
At $E_0=0$, the selected momenta are the unperturbed
zero-energy crossings, $k_x=0$ and $-\pi$,
so the corresponding barred quantities can be used.

The projected impurity matrix therefore takes the form
	\begin{equation}
		H_{\mathrm{imp}}^{\mathrm{edge}}
		=\frac{\zeta U}{N_x}
		|\chi(E_0)\rangle\langle\chi(E_0)|,
		\label{eq:rank-one-impurity}
	\end{equation}
where $
	|\chi(E_0)\rangle=
		(A_1^*(E_0),
		A_2^*(E_0),
		A_3^*(E_0),
		A_4^*(E_0))^{T}.
$

	Thus, for the same impurity position and strength, the
	$\sigma_0$ and $\sigma_z$ projections differ only by an overall
	sign. Within the ideal degenerate four-state upper-edge
	subspace, the rank-one projection produces one projected bright
	combination with a nonzero first-order energy shift and three
	orthonormal projected dark combinations with zero first-order
	shifts. The two impurity projections therefore have the same
	bright and dark combinations, while the bright-state shifts
	have opposite signs. 
The first-order level splitting and its extension to
multiple local impurities are derived in
Appendix~\ref{app:impurity}.
Fig.~\ref{fig:impurity-response} compares the exact
finite-strip spectra with a projection onto a fixed
clean-system low-energy subspace. 
For the blue dots, the full-lattice eigenvalues are ordered
by $|E|$ at each $U$; the 16th-smallest value defines the cutoff,
and states tied at that cutoff within $10^{-10}$ are retained.
This gives 16 states at $U=0$ and 17 at each nonzero $U$ shown.
Let $|\phi_n\rangle$ ($n=1,\ldots,8$) denote the eight
orthonormal eigenstates of the clean finite-lattice
Hamiltonian $H_0$ with the smallest absolute eigenvalues,
ordered by increasing $|E|$.
Each $|\phi_n\rangle$ contains the wave-function amplitudes
on all lattice sites and both orbitals.
We assemble these eigenvectors as the columns of
$Q_8=(|\phi_1\rangle,\ldots,|\phi_8\rangle)$ and keep
$Q_8$ fixed as $U$ varies.
The gray dashed curves are the eigenvalues of the
$8\times8$ projected Hamiltonian
$Q_8^\dagger(H_0+UV_j)Q_8$. Here $V_j$ is the unit-strength local impurity operator defined by $H_{\mathrm{imp}}^{(j)}=UV_j$ in Eq.~\eqref{28}.
In Figs.~\ref{fig:impurity-response}(a) and
\ref{fig:impurity-response}(b), the near-zero levels of the
clean finite strip are already slightly split at $U=0$ because
of its finite width.
The exact finite-size spectrum therefore need not exhibit
exactly one strictly isolated moving eigenvalue. 
Over the nonzero $U$ values shown, a near-zero level moves
toward positive energy for the $\sigma_0$ impurity and toward
negative energy for the $\sigma_z$ impurity, consistent with
the opposite signs of their four-state impurity projections. The fixed eight-state projection is
intended to describe this low-energy trend; deviations at
larger $U$ arise from mixing with states outside the selected
subspace.

To construct Figs.~\ref{fig:impurity-response}(c) and
\ref{fig:impurity-response}(d), we form an $8\times8$ matrix
by evaluating the overlaps of the eight clean low-energy
states over the upper half of the strip ($y>N_y/2$),
summed over both orbitals.
We diagonalize this matrix and use the eigenvectors
corresponding to its four largest eigenvalues as coefficients
to construct four orthonormal linear combinations.
We then diagonalize the unit-strength $\sigma_0$ impurity
projected onto this four-state subspace.
Panel (c) shows the probability density
of the projected bright combination, whereas panel (d) shows
the mean probability density of three orthonormal projected
dark combinations. The bright combination has finite weight
at the impurity site, while each dark combination has a node
there, as required by the rank-one projection.

In summary:
\begin{itemize}
	\item For perturbations proportional to $\sigma_0$ or
	$\sigma_z$, a constant factor shifts the edge energies,
	$\sin k_x$ renormalizes the edge velocities, and
	$\cos k_x$ shifts the zero-energy crossings in momentum.
	These perturbations preserve the twofold degeneracy
	within each valley.
	
	\item The $\sin k_y$ and $\cos k_y$ perturbations can
	lift the degeneracy within each valley. However,
	translation symmetry along $x$ prevents coupling
	between the two valleys, so these weak perturbations
	split copropagating branches without opening a full
	edge gap.
	
	\item A single on-site impurity proportional to either
	$\sigma_0$ or $\sigma_z$ can couple equal-energy
	boundary states from opposite valleys, allowing
	elastic backscattering when the relevant matrix
	elements are nonzero. The two orbital structures
	differ only by an overall sign in the first-order
	projection: each shifts one bright combination and
	leaves three dark combinations unshifted within
	the selected four-state subspace.
	Such impurity-induced mixing and level splitting
	do not imply a thermodynamic edge gap.

\end{itemize}

\section{Discussion and conclusions}

We have developed a boundary-state projection framework
for analyzing the stability of multiple topological edge
modes in the absence of an assumed protecting symmetry.
In the coupled-Chern-insulator model, 
nonzero $d_x$ or $d_y$ coefficients at the shifted crossing couple
counterpropagating branches and open a local edge gap.
In the $C^{[2,2]}$ phase, the
translation-preserving perturbations considered here
cannot couple the two valleys and instead shift the
edge dispersions or split copropagating branches.
These results distinguish edge-gap opening from
degeneracy lifting, crossing displacement, and
velocity renormalization.

Local impurities break translation symmetry and can couple
equal-energy, counterpropagating boundary states from opposite
valleys, allowing elastic backscattering when the corresponding
matrix elements are nonzero. Within the selected four-state
subspace, however, the single 
on-site impurity considered here
has a rank-one projection: only one bright combination acquires
a first-order energy shift, while three dark combinations
remain unshifted.
More generally, the rank of the projected perturbation
determines the number of bright and dark combinations,
but is not by itself a criterion for an edge gap.
For a fixed number of impurities with fixed strengths,
the projected matrix elements between edge states scale as $1/N_x$. The resulting first-order level splitting
therefore vanishes in the thermodynamic limit and
should not be identified with an edge gap that remains
finite in that limit.

These results establish a direct connection between microscopic
perturbations and their action on boundary states, and provide a
practical framework for distinguishing genuine edge-gap opening
from crossing shifts, velocity renormalization,
and finite-size splitting.

\begin{acknowledgments}
	We thank Z.~Yang for helpful discussions and guidance.
	J.~Huang acknowledges support from the Research Start-up
	Fund for High-Level Talents at Inner Mongolia University
	(Project No.~10000-A260015/679).
\end{acknowledgments}

\section*{Data Availability}

The numerical data and custom code supporting the findings
of this study are available from the corresponding authors
upon reasonable request.

\section*{Conflicts of Interest}

The authors declare no conflicts of interest.

\section*{AI Use Disclosure}

OpenAI GPT/Codex and Kimi were used to assist
with scientific consistency checks, code development and
debugging, and the drafting, revision, and language editing
of the manuscript and cover letter. The models used in
Codex were GPT-5.6-sol and GPT-6-astra. The authors formulated
the queries, evaluated and revised the suggestions, and
checked all incorporated material against the analytical
derivations, source code, numerical calculations, figures,
and source literature. All numerical data and figures
reported in this work were generated by code run by the
authors. The authors take full responsibility for the
content of the manuscript.

\appendix

\section{Chern numbers and boundary states of the coupled model}
\label{app:caseI-boundary}
In this section, we determine the Chern number of each
unperturbed block and derive the left-edge wave functions
and dispersions near $k_y=0$ for $0<M<2$.
The two edge modes propagate in opposite directions.
\subsection{Chern numbers}

	For the first block, the mass term can be rewritten as
	\begin{equation}
		m(\boldsymbol{k})
		=M-2+2\sin^2\frac{k_x}{2}
		+2\sin^2\frac{k_y}{2}.
	\end{equation}
	The first-block Hamiltonian $H_{\mathrm I}$ then takes the form
	\begin{equation}
		\begin{aligned}
			H_{\mathrm I}(\boldsymbol{k})
			={}&A\sin k_x\,\sigma_x+A\sin k_y\,\sigma_y\\
			&+\left[
			\Delta-4B\left(
			\sin^2\frac{k_x}{2}+\sin^2\frac{k_y}{2}
			\right)\right]\sigma_z,
		\end{aligned}
	\end{equation}
	with
	\begin{equation}
		A=c_1,\qquad \Delta=M-2,\qquad B=-\frac12.
	\end{equation}
	The dimensionless mass parameter is therefore
	$\Delta/B=4-2M$.
	Using the Chern-number convention and the lattice-model
	result in Ref.~\cite{Shen2012}, the intervals
	$0<\Delta/B<4$ and $4<\Delta/B<8$ correspond to
	$C_{\mathrm I}=+1$ and $-1$, respectively.
	For the occupied band, this gives
	\begin{equation}
		C_{\mathrm I}=
		\begin{cases}
			0,  & |M|>2,\\
			+1, & 0<M<2,\\
			-1, & -2<M<0.
		\end{cases}
	\end{equation}
The bulk gap closes at $M=-2,0,2$, which are excluded
from the above phase.
	
The above result applies to any nonzero $A=c_i$.
For the second block, introducing
$q_x=\pi-k_x$ and $q_y=\pi-k_y$ gives
\begin{equation}
		H_{\mathrm{II}}(\boldsymbol{q})
		= c_2\sin q_x\,\sigma_x + c_2\sin q_y\,\sigma_y
		- m'(\boldsymbol{q})\sigma_z,
\end{equation}
with $m'(\boldsymbol{q}) = M + \cos q_x + \cos q_y$.
This has the same form as $H_{\mathrm I}$ with
$M\to-M$ and $c_1\to c_2$.
This operation introduces no
additional sign in the Chern number. The result above
therefore gives
\begin{equation}
	C_{\mathrm{II}}(M)=C_{\mathrm I}(-M)
	=-C_{\mathrm I}(M).
\end{equation}

\subsection{Boundary solution for $0<M<2$}

	Expanding $H_{\mathrm I}$ about $(k_x,k_y)=(0,0)$ and replacing $k_x$ by $-i\partial_x$ gives
	\begin{equation}
		H_{\mathrm I}\simeq-i c_1\partial_x\sigma_x+c_1k_y\sigma_y
		+\left(M-2-\frac12\partial_x^2+\frac12k_y^2\right)\sigma_z.
	\end{equation}
	The spinor $(-1,i)^{\mathsf T}/\sqrt2$ is a $\sigma_y=-1$ eigenstate and obeys $\sigma_x\chi_1=-i\sigma_z\chi_1$. The transverse equation therefore reduces to
	\begin{equation}
		\left[-c_1\partial_x+M-2-\frac12\partial_x^2+\frac12k_y^2\right]f_1(x)=0.
	\end{equation}
	With $f_1\propto e^{-\lambda x}$, one obtains
	\begin{equation}
		\lambda^2-2c_1\lambda-K=0,
		\qquad K=2(M-2)+k_y^2,
	\end{equation}
	and hence $\lambda_1^\pm=c_1\pm\sqrt{c_1^2+K}$. The boundary condition $f_1(0)=0$ fixes the difference of the two exponentials. Repeating the calculation in the second block with the $\sigma_y=+1$ spinor gives the same transverse equation with $c_1\to c_2$. The remaining $k_y\sigma_y$ term yields $E_1=-c_1k_y$ and $E_2=c_2k_y$.

	For either block,
	\begin{equation}
		1=|\mathcal N_i|^2\int_0^\infty
		\left|e^{-\lambda_i^+x}-e^{-\lambda_i^-x}\right|^2dx
	\end{equation}
	gives
	\begin{equation}
		\mathcal N_i=\sqrt{\frac{|c_iK|}{|c_i^2+K|}}
	\end{equation}
in a gauge where $\mathcal N_i$ is real; this expression applies for
$\mathcal D_i\neq0$.
Under the normalizability condition $K<0$ and for $c_i>0$,
both $\lambda_i^\pm$ are real when
$\mathcal D_i=c_i^2+K>0$.
For $\mathcal D_i<0$, they form a complex-conjugate pair
with positive real part $c_i$. 
At $\mathcal D_i=0$, the two decay roots coincide, and the
spatial part of the wave function is proportional to
$x e^{-c_i x}$.

\section{Perturbation projections for the coupled model}
\label{app:caseI-projection}
In this section, by using the edge states derived in Appendix~\ref{app:caseI-boundary},
we evaluate the spinor matrix elements and spatial integrals that
give the projections in Table~\ref{tab:complete_projection}.
In particular, we show why the $\sin k_x$ term has zero projection
in the quadratic continuum approximation.
\subsection{Spinor matrix elements}

	Using the spinors $\chi_1$ and $\chi_2$ in the main text,
	write $S^{ij}=(S_{ab}^{ij})_{a,b=1,2}$, where
	$S_{ab}^{ij}=\chi_a^\dagger\Gamma_{ij}\chi_b$ and
	$\Gamma_{ij}=\tau_i\otimes\sigma_j$.
	The eight nonzero spinor matrices are
	\begin{equation}
		\begin{aligned}
			S^{00}&=\begin{pmatrix}1&0\\0&1\end{pmatrix},
			& S^{02}&=\begin{pmatrix}-1&0\\0&1\end{pmatrix},\\
			S^{11}&=\begin{pmatrix}0&-i\\i&0\end{pmatrix},
			& S^{13}&=\begin{pmatrix}0&-1\\-1&0\end{pmatrix},\\
			S^{21}&=\begin{pmatrix}0&-1\\-1&0\end{pmatrix},
			& S^{23}&=\begin{pmatrix}0&i\\-i&0\end{pmatrix},\\
			S^{30}&=\begin{pmatrix}1&0\\0&-1\end{pmatrix},
			& S^{32}&=\begin{pmatrix}-1&0\\0&-1\end{pmatrix}.
		\end{aligned}
		\label{eq:caseI-spinor-matrices}
	\end{equation}
	The other eight spinor matrices vanish.
	These matrices contain only the internal spinor factors;
	the full projected matrix elements also include the corresponding
	spatial overlaps $I_{ab}[h]$.

	For an off-diagonal spatial overlap $a_h\equiv I_{12}[h]$, define
	\begin{equation}
		\mu_1(a_h)=\begin{pmatrix}0&a_h\\a_h^*&0\end{pmatrix},
		\qquad
		\mu_2(a_h)=\begin{pmatrix}0&-ia_h\\ia_h^*&0\end{pmatrix}.
	\end{equation}
	The matrices $\widetilde{\mu}_{1,2}$ in
	Table~\ref{tab:complete_projection} are obtained by setting
	$a_h=\nu_{12}$.

\subsection{Momentum-dependent overlap factors}

	Let $S_{ab}=\langle f_a|f_b\rangle$. Normalization gives $S_{11}=S_{22}=1$.
	For $\mathcal D_a\neq0$, direct integration of the
	two-exponential profiles gives
	\begin{equation}
		S_{12}=\frac{2\sqrt{c_1c_2}}{c_1+c_2}\nu_{12}
		\equiv\rho\nu_{12},
	\end{equation}
	where the phase factors are listed in Table~\ref{tab:sector_matrices}.

	\begin{table}[t]
		\centering
		\scriptsize
		\caption{
			Explicit forms of
			$\widetilde{\mu}_1=\mu_1(\nu_{12})$ and
			$\widetilde{\mu}_2=\mu_2(\nu_{12})$
			in the four sign sectors of $\mathcal D_i=c_i^2+K$,
			using the boundary-state phase convention of
			Appendix~\ref{app:caseI-projection}.
			The same $\widetilde{\mu}$ matrices apply to all nonzero
			off-diagonal projections in
			Table~\ref{tab:complete_projection},
			including those of $\cos k_x$.
			Their sector dependence reflects the chosen
			basis phases and does not by itself imply
			a change in the edge spectrum.
			The case $\mathcal D_i=0$ is not encountered for the parameters of
			Figs.~\ref{F1} and \ref{F2}.
		}
		\label{tab:sector_matrices}
		
		\renewcommand{\arraystretch}{1.35}
		
		\begin{tabular*}{\columnwidth}
			{@{\extracolsep{\fill}}c|ccc@{}}
			\hline
			Sector
			& $\nu_{12}$
			& $\widetilde{\mu}_1$
			& $\widetilde{\mu}_2$ \\
			\hline
			
			$\mathcal D_1<0,\ \mathcal D_2<0$
			& $1$
			& $\mu_x$
			& $\mu_y$ \\
			
			$\mathcal D_1>0,\ \mathcal D_2>0$
			& $1$
			& $\mu_x$
			& $\mu_y$ \\
			
			$\mathcal D_1<0,\ \mathcal D_2>0$
			& $-i$
			& $\mu_y$
			& $-\mu_x$ \\
			
			$\mathcal D_1>0,\ \mathcal D_2<0$
			& $i$
			& $-\mu_y$
			& $\mu_x$ \\
			
			\hline
		\end{tabular*}
	\end{table}

	Because $k_y$ is independent of $x$, the constant, sine, and cosine factors simply multiply $S_{ab}$:
	\begin{align}
		I_{ab}[h_0]&=h_0S_{ab},\\
		I_{ab}[\sin k_y]&\simeq k_yS_{ab},\\
		I_{ab}[\cos k_y]&\simeq
		\left(1-\frac12k_y^2\right)S_{ab}.
	\end{align}

	For $\sin k_x\simeq-i\partial_x$, define
	\begin{equation}
		D_{ab}=\int_0^\infty f_a^*(x)f_b'(x)\,dx.
	\end{equation}
	The two-exponential profiles satisfy
	\begin{equation}
		f_i''=-2c_if_i'+Kf_i,
		\label{eq:profile-ode}
	\end{equation}
	with the same real $K$ for both states.
	Since $f_i(0)=f_i(\infty)=0$, integration by parts gives
	\begin{equation}
		\begin{aligned}
			\int_0^\infty f_a^*f_b''\,dx
			&=-2c_bD_{ab}+KS_{ab}\\
			&=\int_0^\infty f_a''{}^*f_b\,dx\\
			&=2c_aD_{ab}+KS_{ab}.
		\end{aligned}
	\end{equation}
	Thus $(c_a+c_b)D_{ab}=0$.
	For the positive $c_i$ considered here, the spatial
	matrix elements are therefore
	\begin{equation}
		\begin{aligned}
			I_{ab}[\sin k_x]
			&\simeq-i\int_0^\infty f_a^*(x)f_b'(x)\,dx\\
			&=-iD_{ab}=0,
			\qquad a,b=1,2.
		\end{aligned}
		\label{eq:sin-kx-overlap}
	\end{equation}
	Hence both diagonal and off-diagonal projections
	vanish within the quadratic continuum approximation.

\subsection{Projection of $\cos k_x$}

	The continuum substitution must be made in the order
	\begin{equation}
		\cos k_x\simeq1-\frac{k_x^2}{2}
		\quad\xrightarrow{k_x\to-i\partial_x}\quad
		1+\frac12\partial_x^2.
	\end{equation}
 Equation~\eqref{eq:profile-ode}, together with $D_{ab}=0$, gives
	\begin{equation}
		\int_0^\infty f_a^*f_b''dx=KS_{ab}.
	\end{equation}
	Consequently,
	\begin{equation}
		I_{ab}[\cos k_x]
		=\left(1+\frac K2\right)S_{ab}.
	\end{equation}
The diagonal and off-diagonal elements are given in
Table~\ref{tab:complete_projection}.
At $k_y=0$, $K+2=2(M-1)$, explaining the vanishing of the off-diagonal $\cos k_x$ projection at $M=1$.

\section{Edge-gap opening and degeneracy lifting}
\label{app:two-branch}

In this section, we use a two-branch Hamiltonian to distinguish local edge-gap
opening from degeneracy lifting under weak perturbations. For
counterpropagating branches, a nonzero coupling at the crossing
of the diagonal dispersions opens a local gap; for copropagating
branches, splitting the degeneracy does not by itself open a gap.

\subsection{Two-branch model}

Consider two edge branches crossing at $q=0$ and $E=0$.
Including a weak perturbation, their effective Hamiltonian is
\begin{equation}
	H(q)=
	\begin{pmatrix}
		\varepsilon_1(q)&\delta m(q)\\
		\delta m^*(q)&\varepsilon_2(q)
	\end{pmatrix},
	\qquad
	\varepsilon_i(q)=v_iq+\delta u_i(q),
	\label{eq:two-branch-full-H}
\end{equation}
where $v_i$ are nonzero signed velocities and $\delta$
controls the perturbation strength.
The matrix elements are smooth near the crossing and admit
the expansions
\begin{equation}
	\begin{aligned}
		u_i(q)&=u_{i,0}+u_{i,1}q+u_{i,2}q^2+O(q^3),\\
		m(q)&=m_0+m_1q+m_2q^2+O(q^3).
	\end{aligned}
\end{equation}
The eigenvalues are
\begin{equation}
	E_\pm(q)=
	\frac{\varepsilon_1(q)+\varepsilon_2(q)}{2}
	\pm
	\sqrt{
		\frac{[\varepsilon_1(q)-\varepsilon_2(q)]^2}{4}
		+\delta^2|m(q)|^2
	}.
	\label{eq:two-branch-spectrum}
\end{equation}
Both bands are continuous.
The following arguments concern a fixed small interval
around $q=0$ and sufficiently weak perturbations.

\subsection{Local gap and degeneracy lifting}

	Retaining the quadratic momentum dependence introduced
	above, define
	\begin{equation}
	\begin{aligned}
		D(q)={}&
		\sqrt{
			\frac{[\varepsilon_1(q)-\varepsilon_2(q)]^2}{4}
			+\delta^2|m(q)|^2}\\
		&-\frac{|\varepsilon_1(q)-\varepsilon_2(q)|}{2}
		\geq0.
		\end{aligned}
	\end{equation}
	The eigenvalues can then be rewritten as
	\begin{equation}
		\begin{aligned}
			E_+(q)&=
			\max\{\varepsilon_1(q),\varepsilon_2(q)\}+D(q),\\
			E_-(q)&=
			\min\{\varepsilon_1(q),\varepsilon_2(q)\}-D(q).
		\end{aligned}
	\end{equation}
	Here the maximum and minimum compare the two
	diagonal energies at the same momentum.
	Thus the off-diagonal coupling cannot lower the
	larger eigenvalue below the larger diagonal energy
	or raise the smaller eigenvalue above the smaller
	diagonal energy.
	
	For counterpropagating branches, $v_1v_2<0$,
	sufficiently weak perturbations preserve the opposite
	monotonicities of the diagonal branches.
	Let their shifted crossing satisfy
	\begin{equation}
		\varepsilon_1(q_*)=\varepsilon_2(q_*)=E_*.
	\end{equation}
	Since one diagonal branch increases and the other
	decreases, one diagonal energy is above $E_*$
	and the other is below it on either side of $q_*$.
	Consequently, for $q\neq q_*$,
	\begin{equation}
		\begin{aligned}
			E_+(q)
			&=\max\{\varepsilon_1(q),\varepsilon_2(q)\}
			+D(q)>E_*,\\
			E_-(q)
			&=\min\{\varepsilon_1(q),\varepsilon_2(q)\}
			-D(q)<E_*.
		\end{aligned}
	\end{equation}
	At the crossing itself,
	\begin{equation}
		E_\pm(q_*)=E_*\pm|\delta m(q_*)|.
	\end{equation}
	If $\delta m(q_*)\neq0$, the upper band is therefore
	strictly above $E_*$ and the lower band strictly
	below $E_*$ throughout the interval.
	Both bands are continuous on the fixed closed
	interval and attain their extrema, so
	\begin{equation}
		\min_q E_+(q)>E_*>\max_q E_-(q).
	\end{equation}
	This establishes a local spectral gap,
	\begin{equation}
		\Delta_{\mathrm{loc}}
		=\min_q E_+(q)-\max_q E_-(q)>0.
	\end{equation}
	The coupling must be evaluated at the actual crossing:
	\begin{equation}
		m(q_*)=m_0+m_1q_*+m_2q_*^2.
	\end{equation}
	If this coupling vanishes, the quadratic model
	retains a band touching at $(q_*,E_*)$.
	The gap need not be centered at zero energy.

	For copropagating branches, $v_1v_2>0$,
	a splitting at a fixed momentum does not imply
	a spectral gap.
	At the endpoints of the fixed interval around $q=0$,
	both unperturbed branches are negative at one end
	and positive at the other.
	Sufficiently weak perturbations preserve these
	endpoint signs for both $E_+(q)$ and $E_-(q)$.
	Since the eigenvalues remain continuous in momentum,
	each band must still cross zero within the interval.
	The zero-energy momenta may shift and may or may
	not coincide, depending on the perturbation.
	Thus no local gap opens around zero energy,
	irrespective of whether the band degeneracy is lifted.

\section{Boundary-state normalization and overlaps in the
	$C^{[2,2]}$ phase}
\label{app:caseII-basis}
In this section, for the $C^{[2,2]}$ phase, we normalize the upper-edge states in
the semi-infinite limit and calculate the overlap between the two
states at each fixed $k_x$ where both decay roots are normalizable.
This overlap determines the orthonormal basis used in the
perturbation analysis.

	Starting from the boundary states defined in the main
	text, the normalization condition in the semi-infinite
	limit is
	\begin{equation}
		\begin{aligned}
			1
			&=\mathcal N_a(k_x)^2
			\sum_{j_y=1}^{\infty}
			|\rho_a(k_x)|^{2(j_y-1)}
			=\frac{\mathcal N_a(k_x)^2}{1-|\rho_a(k_x)|^2}.
		\end{aligned}
	\end{equation}
	Choosing $\mathcal N_a(k_x)$ real and positive gives
	$\mathcal N_a(k_x)=\sqrt{1-|\rho_a(k_x)|^2}$.

	For two root states at the same $k_x$, their overlap is
	\begin{equation}
		\begin{aligned}
			S_{ab}(k_x)
			&=\mathcal N_a(k_x)\mathcal N_b(k_x)
			\sum_{j_y=1}^{\infty}
			[\rho_a^*(k_x)\rho_b(k_x)]^{j_y-1}\\
			&=\frac{\mathcal N_a(k_x)\mathcal N_b(k_x)}
			{1-\rho_a^*(k_x)\rho_b(k_x)}.
		\end{aligned}
	\end{equation}
	The series converges because both roots have
	modulus less than one.
	For distinct roots, $|S_{ab}(k_x)|<1$, so
	$g_{ab}(k_x)=\sqrt{1-|S_{ab}(k_x)|^2}$ is nonzero
	and the Gram--Schmidt construction used in the main
	text is well defined.
	Substituting the crossing-point roots in
	Eq.~\eqref{eq:rho-exact} gives the normalization
	coefficients and overlaps quoted there.

\section{Translation-preserving perturbations in the
	$C^{[2,2]}$ phase}
\label{app:caseII-projection}
In this section, with open boundaries along $y$, the $\sin k_y$ and $\cos k_y$
perturbations act as nearest-neighbor hopping terms. We evaluate
their matrix elements between the two upper-edge states at fixed
$k_x$ to obtain the projected matrices in
Eqs.~\eqref{eq:Msin-main} and \eqref{eq:Mcos-main}.

	Under OBC along $y$, to be consistent with the Fourier transform of the Hamiltonian in the main text, we use the following Fourier-transform convention:
	\begin{align}
		c_y &= \frac{1}{\sqrt{N_y}} \sum_{k_y} e^{i k_y (N_y + 1 - y)} c_{k_y}
	\end{align}

	the perturbations $\delta\sin k_y$ and
	$\delta\cos k_y$ become
	\begin{align}
		\delta\sin k_y
		&=\frac{-i\delta}{2}\sum_{n=1}^{N-1}
		\left(c_{n+1}^\dagger c_n-c_n^\dagger c_{n+1}\right),\\
		\delta\cos k_y
		&=\frac{\delta}{2}\sum_{n=1}^{N-1}
		\left(c_{n+1}^\dagger c_n+c_n^\dagger c_{n+1}\right),
	\end{align}
	In the nonorthogonal root basis at fixed $k_x$,
	\begin{align}
		\left\langle\psi_i(k_x)\left|
		\sum_n c_{n+1}^\dagger c_n
		\right|\psi_j(k_x)\right\rangle
		&=\rho_i^*(k_x)
		\langle\psi_i(k_x)|\psi_j(k_x)\rangle,\\
		\left\langle\psi_i(k_x)\left|
		\sum_n c_n^\dagger c_{n+1}
		\right|\psi_j(k_x)\right\rangle
		&=\rho_j(k_x)
		\langle\psi_i(k_x)|\psi_j(k_x)\rangle.
	\end{align}

	The resulting projected matrices are given in
	Eqs.~\eqref{eq:Msin-main} and \eqref{eq:Mcos-main}.

\section{Local-impurity projection and finite-rank generalization}
\label{app:impurity}

	In this section, we first state the adjugate form of the generalized
	matrix-determinant lemma and its rank-one special case.
	We then apply these identities to the four orthonormal
	boundary states at the same unperturbed energy $E_0$
	defined in the main text, deriving the first-order
	level splitting for a single impurity and extending
	the projection to multiple local impurities.

\subsection{Adjugate form of the matrix-determinant lemma}

	Let $\mathcal B$ be an $n\times n$ matrix and let
	$u_p,v_p$ be $n$-component column vectors.
	Define
	\begin{equation}
		\Delta_0=0,
		\qquad
		\Delta_p=\sum_{j=1}^{p}u_jv_j^{\mathsf T},
		\qquad p=1,\ldots,m.
	\end{equation}
	The generalized matrix-determinant lemma
	\cite[Theorem 2]{Vrabel2016} gives
	\begin{equation}
		\begin{aligned}
			\det(\mathcal B+\Delta_m)
			={}&\det\mathcal B
			+\sum_{p=1}^m
			v_p^{\mathsf T}
			\operatorname{adj}(\mathcal B+\Delta_{p-1})
			u_p,
		\end{aligned}
		\label{eq:impurity-general-adjugate}
	\end{equation}
	where $\operatorname{adj}$ denotes the adjugate matrix.
	This identity does not require $\mathcal B$ or any
	intermediate matrix to be invertible.
	
	For a single rank-one update, $m=1$, it reduces to
	\begin{equation}
		\det(\mathcal B+uv^{\mathsf T})
		=
		\det\mathcal B+
		v^{\mathsf T}\operatorname{adj}(\mathcal B)u.
		\label{eq:impurity-rank-one-adjugate}
	\end{equation}
For the Hermitian outer products used below, choose
$u=-g|\chi\rangle$ and $v=\bigl(|\chi\rangle\bigr)^*$,
so that
\[
v^{\mathsf T}
=\left[\bigl(|\chi\rangle\bigr)^*\right]^{\mathsf T}
=\bigl(|\chi\rangle\bigr)^\dagger
=\langle\chi|,
\]
and hence
$uv^{\mathsf T}=-g|\chi\rangle\langle\chi|$.
	The rank-one identity therefore becomes
	\begin{equation}
		\begin{aligned}
			\det\!\left(
			\mathcal B-g|\chi\rangle\langle\chi|
			\right)
			={}&\det\mathcal B
			-g\langle\chi|
			\operatorname{adj}(\mathcal B)
			|\chi\rangle.
		\end{aligned}
		\label{eq:impurity-hermitian-adjugate}
	\end{equation}
	The Hermitian conjugate thus follows from the choice
	$v=\chi^*$; the transpose in the original identity
	is unchanged.

\subsection{First-order splitting of degenerate boundary states}

For the four orthonormal boundary states selected in
the main text, the unperturbed energies are equal:
\begin{equation}
	H_0|\varphi_a(k_a)\rangle
	=E_0|\varphi_a(k_a)\rangle,
	\qquad a=1,\ldots,4.
\end{equation}
Consequently,
\begin{equation}
	\langle\varphi_a(k_a)|H_0|\varphi_b(k_b)\rangle
	=E_0\delta_{ab}.
\end{equation}
Combining this result with the projected impurity
matrix gives
\begin{equation}
	H_{\mathrm{eff}}
	=E_0\mathbb I_4
	+u_0|\chi(E_0)\rangle\langle\chi(E_0)|,
	\qquad u_0=\frac{\zeta U}{N_x},
\end{equation}
where $|\chi(E_0)\rangle$ is defined in the main text.
Here $\zeta=+1$ for a $\sigma_0$ impurity and
$\zeta=-1$ for a $\sigma_z$ impurity.

To obtain the first-order level splitting, set
$\mathcal A=(E-E_0)\mathbb I_4$.
	Applying Eq.~\eqref{eq:impurity-hermitian-adjugate}
	with $\mathcal B=\mathcal A$, $g=u_0$, and
	$|\chi\rangle=|\chi(E_0)\rangle$ gives

\begin{equation}
	\begin{aligned}
		\det(E\mathbb I_4-H_{\mathrm{eff}})
		={}&\det\mathcal A
		-u_0\langle\chi(E_0)|
		\operatorname{adj}(\mathcal A)
		|\chi(E_0)\rangle.
	\end{aligned}
\end{equation}
Since
\begin{equation}
	\begin{aligned}
		\det\mathcal A&=(E-E_0)^4,\\
		\operatorname{adj}(\mathcal A)
		&=(E-E_0)^3\mathbb I_4,
	\end{aligned}
\end{equation}
the characteristic equation becomes
\begin{equation}
	\begin{aligned}
		&(E-E_0)^3
		\left[
		E-E_0-u_0\langle\chi(E_0)|\chi(E_0)\rangle
		\right]
		=0.
	\end{aligned}
\end{equation}
Its roots are
\begin{equation}
	\begin{aligned}
		E_{\mathrm{bright}}
		&=E_0+\frac{\zeta U}{N_x}
		\sum_{a=1}^{4}|A_a(E_0)|^2,\\
		E_{\mathrm{dark}}
		&=E_0
		\qquad\text{(threefold)}.
	\end{aligned}
	\label{eq:on-shell-impurity-spectrum}
\end{equation}

For $U\neq0$, the impurity shifts one linear combination
of the boundary states, called the bright state.
Its normalized form is
\begin{equation}
	|B(E_0)\rangle
	=
	\frac{
		\displaystyle\sum_{a=1}^{4}
		A_a^*(E_0)|\varphi_a(k_a)\rangle
	}{
		\displaystyle\sqrt{
			\sum_{a=1}^{4}|A_a(E_0)|^2
		}
	}.
	\label{eq:impurity-bright-state}
\end{equation}
The three independent combinations orthogonal to
$|B(E_0)\rangle$, called dark states, correspond to
the three zero eigenvalues of the projected impurity
matrix and therefore receive no first-order energy shift.

Their energies remain $E_0$ to first order, and hence
remain zero when $E_0=0$.
These are first-order perturbative results within the
selected subspace, not necessarily exact eigenvalues of the full
Hamiltonian with the impurity.

\subsection{Finite-rank generalization}

For $N_{\mathrm{imp}}$ point impurities at sites $i_p$ with strengths
$U_p$, let $\zeta_p=+1$ or $-1$ for a $\sigma_0$
or $\sigma_z$ impurity, respectively.
The matrix elements between the selected
boundary states are
\begin{equation}
	\begin{aligned}
		\langle\varphi_a|H_{\mathrm{imp}}|\varphi_b\rangle
		&=
		\sum_{p=1}^{N_{\mathrm{imp}}}\zeta_p U_p
		\langle\varphi_a|
		c_{i_p,B}^{\dagger}c_{i_p,B}
		|\varphi_b\rangle\\
		&=
		\frac{1}{N_x}\sum_{p=1}^{N_{\mathrm{imp}}}
		\zeta_p U_p A_{ap}^*A_{bp}.
	\end{aligned}
\end{equation}
Here $|\varphi_a\rangle=|\varphi_a(k_a)\rangle$,
and $A_{ap}$ is obtained from the single-impurity
expression for $A_a(E_0)$ by replacing
$(x_0,y_0)$ with the position $(x_p,y_p)$
of the $p$th impurity.

Define the $4\times N_{\mathrm{imp}}$ matrix $W$ and the
diagonal strength matrix $\mathcal U$ by
\begin{equation}
	\begin{aligned}
		W_{ap}&=A_{ap}^*,\\
		\mathcal U&=
		\operatorname{diag}\left(
		\frac{\zeta_1 U_1}{N_x},\ldots,
		\frac{\zeta_{N_{\mathrm{imp}}} U_{N_{\mathrm{imp}}}}{N_x}
		\right).
	\end{aligned}
\end{equation}
The projected perturbation is then
\begin{equation}
	V_{\mathrm{imp}}=W\mathcal U W^\dagger,
	\qquad
	\operatorname{rank}V_{\mathrm{imp}}
	\leq\min(4,N_{\mathrm{imp}}).
\end{equation}
The rank depends on the impurity positions and
strengths; $N_{\mathrm{imp}}$ impurities do not necessarily
produce a rank-$N_{\mathrm{imp}}$ perturbation.

For the $p$th impurity, define
\begin{equation}
	|\chi_p\rangle=
	\begin{pmatrix}
		A_{1p}^*\\
		A_{2p}^*\\
		A_{3p}^*\\
		A_{4p}^*
	\end{pmatrix},
	\qquad
	V_p=\frac{\zeta_p U_p}{N_x}
	|\chi_p\rangle\langle\chi_p|.
\end{equation}
Thus $|\chi_p\rangle$ is the $p$th column of $W$,
and $V_{\mathrm{imp}}=\sum_{p=1}^{N_{\mathrm{imp}}}V_p$.

To obtain the characteristic polynomial, define
\begin{equation}
	\begin{aligned}
		\mathcal A_0(E)&=(E-E_0)\mathbb I_4,\\
		\mathcal A_p(E)&=\mathcal A_0(E)
		-\sum_{j=1}^{p}V_j,
		\qquad p=1,\ldots,N_{\mathrm{imp}}.
	\end{aligned}
\end{equation}

	Applying Eq.~\eqref{eq:impurity-general-adjugate}
	with
	\begin{equation}
		\mathcal B=\mathcal A_0(E),
		\qquad
		u_p=-\frac{\zeta_p U_p}{N_x}|\chi_p\rangle,
		\qquad
		v_p=\bigl(|\chi_p\rangle\bigr)^*,
	\end{equation}
	so that $\mathcal B+\Delta_{p-1}=\mathcal A_{p-1}(E)$,
	gives
\begin{equation}
	\begin{aligned}
		\det\mathcal A_{N_{\mathrm{imp}}}(E)
		={}&\det\mathcal A_0(E)\\
		&-\sum_{p=1}^{{N_{\mathrm{imp}}}}\frac{\zeta_p U_p}{N_x}
		\langle\chi_p|
		\operatorname{adj}\!\bigl(\mathcal A_{p-1}(E)\bigr)
		|\chi_p\rangle.
	\end{aligned}
\end{equation}
Here $\mathcal A_{p-1}(E)$ includes the first
$p-1$ impurities.
For the selected equal-energy states,
$\det\mathcal A_0(E)=(E-E_0)^4$.

For specified impurity positions and strengths,
the first-order level splitting can be calculated
from the above expression by solving
$\det\mathcal A_{N_{\mathrm{imp}}}(E)=0$.
For a general counting argument, however, it is
sufficient to determine the number of bright
combinations without evaluating their individual
energy shifts.

Let $r=\operatorname{rank}V_{\mathrm{imp}}$.
Since $V_{\mathrm{imp}}$ is Hermitian, a unitary
matrix $Q$ brings it to the form
\begin{equation}
	Q^\dagger V_{\mathrm{imp}}Q
	=\operatorname{diag}\!\left(
	\lambda_1,\ldots,\lambda_r,
	\underbrace{0,\ldots,0}_{4-r}
	\right),
\end{equation}
where $\lambda_\ell\neq0$ for $\ell=1,\ldots,r$.
Within the selected equal-energy subspace,
$H_{\mathrm{eff}}=E_0\mathbb I_4+V_{\mathrm{imp}}$.
The unperturbed term is unchanged by this basis
transformation, so the eigenvalues of
$V_{\mathrm{imp}}$ give the first-order energy shifts.
The $r$ eigenvectors associated with nonzero
eigenvalues define bright combinations, whereas
the remaining $4-r$ independent combinations are dark, remaining at $E_0$
to first order.
Consequently,
\begin{equation}
	\begin{aligned}
		N_{\mathrm{bright}}
		&=r\leq\min(4,{N_{\mathrm{imp}}}),\\
		N_{\mathrm{dark}}
		&=4-r\geq\max(0,4-{N_{\mathrm{imp}}}).
	\end{aligned}
\end{equation}
The number of impurities thus provides an upper bound
on the number of bright combinations, rather than
fixing it: the actual rank depends on the impurity
amplitudes and signed strengths.
For a single impurity with a nonzero projection,
$r=1$, recovering one bright and three dark
combinations.

\bibliography{maintext_references}
	
\end{document}